\documentclass[twocolumn,trackchanges]{aastex631}

\usepackage{amsmath}
\usepackage{bm}
\usepackage{graphicx}
\usepackage{booktabs}
\usepackage{natbib}
\usepackage{capt-of}

\newcommand{\vE}{\mathbf{v}_{E}}
\newcommand{\vi}{\mathbf{v}_{\mathrm{i}}}
\newcommand{\ve}{\mathbf{v}_{\mathrm{e}}}
\newcommand{\kappaVec}{\bm{\kappa}}
\newcommand{\bdotgradb}{(\hat{\bm{b}}\cdot\nabla)\hat{\bm{b}}}

\shorttitle{Magnetic Energy Conversion in Magnetotail Reconnection}
\shortauthors{Wang et al.}

\begin{document}

\title{Magnetic Energy Conversion during Turbulent Reconnection in the Earth's Magnetotail}

\correspondingauthor{Yanwen Wang}
\email{ywwang@udel.edu}

\author[0000-0003-4736-4947]{Yanwen Wang}
\affiliation{University of Maryland, College Park, Department of Physics}

\author[0000-0002-5435-3544]{M. Swisdak}
\affiliation{University of Maryland, College Park, Institute for Research in Electronics and Applied Physics}

\author[0000-0002-9150-1841]{J. F. Drake}
\affiliation{University of Maryland, College Park, Department of Physics, the Institute for Physical Science and Technology and the Joint Space-Science Institute}

\author[0000-0003-1861-4767]{Michael A. Shay}
\affiliation{University of Delaware, Department of Physics and Astronomy}

\author[0000-0001-8478-5797]{Alexandros Chasapis}
\affiliation{Laboratory of Physics and Chemistry of the Environment and Space (LPC2E), OSUC, Univ Orleans, CNRS, CNES, 45071 Orleans, France}
\affiliation{Laboratory for Atmospheric and Space Physics, University of Colorado Boulder, Boulder, CO 80303, USA}

\author[0000-0001-5515-1998]{Giulia Cozzani}
\affiliation{Laboratory of Physics and Chemistry of the Environment and Space (LPC2E), OSUC, Univ Orleans, CNRS, CNES, 45071 Orleans, France}

% -----------------------------------------------------------------------------
% Abstract: ApJ/ApJL abstracts are normally concise; keep final version <250 words.
% -----------------------------------------------------------------------------
\begin{abstract}
%Magnetic reconnection drives bulk plasma heating and energization in the heliosphere and the broader universe. 
Mechanisms for the release of magnetic energy are explored with Magnetospheric Multiscale (\textit{MMS}) mission data taken during turbulent reconnection in the Earth's magnetotail and the results contrasted with data taken during periods of magnetosheath turbulence. Magnetic energy conversion can be decomposed into contributions from parallel electric fields, compressions or expansions, and magnetic tension.
A key energization channel is field-line contraction, whose guiding-center proxy, Fermi acceleration, is proportional to $\vE\cdot\kappaVec$, where $\vE=\bm{E}\times\bm{B}/B^2$ and $\kappaVec=\bdotgradb$ is the magnetic curvature.  
%We compute $\kappaVec$ using the four-spacecraft magnetic-field gradient and compare probability distribution functions of $\vE\cdot\kappaVec$, $\vi\cdot\kappaVec$, and $\ve\cdot\kappaVec$ in several turbulent magnetotail intervals. 
The magnetotail events exhibit positive skewnesses in flow-curvature distributions, indicating energy conversion due to field-line contraction. 
%The magnetosheath events do not exhibit such skewness.
The magnetosheath events do not exhibit a consistent positive skewness across intervals and diagnostics.
 %while the magnetic tension term is proportional to $\vE\cdot\kappaVec$. 
The parallel electric-field term is consistently smaller implying that energy conversion is primarily due to the other terms, a result consistent with the dominance of the ion bulk flow and enthalpy flux during reconnection. 
The compressional contribution is comparable to, and sometimes larger than, the tension contribution.
However, the compression terms have both positive and negative skews in the magnetotail events, so their overall role remains unclear. 
A complementary particle-in-cell simulation demonstrates how these contributions are organized spatially. 
Reconnection outflows feature large tension-driven energy release while parallel electric field work remains highly localized near the x-lines. Thus, both observations and simulation results support field-line contraction as a robust signature of reconnection-driven energy release while revealing that compressional energy exchange can also play an important role.
%These observations support field-line contraction as a robust reconnection signature while showing that compressional energy conversion is an equally important component of the energy budget. % in magnetotail reconnections.

\end{abstract}


\section{Introduction}\label{sec:intro}

Magnetic reconnection is a fundamental process that changes magnetic connectivity and converts magnetic energy into plasma bulk flow and internal energy.
It is widely invoked as a mechanism for strong plasma energization, including heating and the formation of nonthermal particle populations in heliospheric \citep{su2013imaging,liu2025ohm}, magnetospheric \citep{burch2016magnetic, ergun2020observations}, and astrophysical environments \citep{guo2024magnetic}. 
In the Earth's space environment, magnetic reconnection occurs in the magnetotail \citep{ergun2020observations,rajhans2025energy} and magnetosheath \citep{retino2007situ,phan2018electron,stawarz2019properties}, mediating energy conversion and driving magnetospheric dynamics \citep{dungey1961interplanetary}.

Understanding how magnetic reconnection releases energy and accelerates and heats the plasma is therefore a key scientific problem.
The guiding-center framework provides a useful description of particle energization.
Within this framework, energization can be separated into contributions associated with parallel electric fields, curvature-drift motion, and betatron dynamics associated with changes in the magnetic-field strength \citep{northrop1963adiabatic, dahlin2014mechanisms}.
The curvature-drift contribution is closely related to magnetic-tension work at the fluid level and becomes positive when curved magnetic structures move toward their centers of curvature, corresponding to field-line contraction, while it is negative when magnetic field lines stretch.
% add a statement for negative contribution
Particles interacting with these contracting structures can gain energy through a Fermi-type process \citep{drake2006electron}.
Parallel electric-field energization is often concentrated in localized current structures, while contraction-related energization acts at larger spatial scales \citep{dahlin2014mechanisms, dahlin2016parallel}.

Particle-in-cell (PIC) simulations have provided extensive support for this picture. 
In non-relativistic reconnection, simulations show that Fermi-type energization dominates electron energization, particularly in antiparallel or weak-guide-field configurations, while parallel electric fields contribute more locally and may be less efficient at producing energetic particles \citep{dahlin2014mechanisms, dahlin2016parallel,li2019formation}. 
In relativistic reconnection, fully kinetic simulations further show that first-order Fermi acceleration associated with curvature drifts can generate hard power-law particle spectra, demonstrating that the same curvature-driven mechanism can operate in high-energy astrophysical plasmas \citep{guo2014formation,sironi2014relativistic,guo2021magnetic, guo2024magnetic}. 

The mechanisms that describe the release of magnetic energy can be categorized even when the guiding center model of particle dynamics is invalid \citep{dahlin2016parallel,beresnyak2016first}.
%Rewriting Poynting's theorem in terms of $\vE$ gives
The electromagnetic energy conversion is described by Poynting's theorem:
\begin{equation}
    \frac{\partial}{\partial t} \left( \frac{\varepsilon_0 E^2}{2} + \frac{B^2}{2 \mu_0} \right) + \nabla \cdot \left( \frac{\mathbf{E} \times \mathbf{B}}{\mu_0} \right) = - \mathbf{J} \cdot \mathbf{E},
    \label{eq:em_energy_total}
\end{equation}
where $\mathbf{E}$ and $\mathbf{B}$ denote local electric and magnetic fields, respectively.
With the assumption
%Neglecting electric-field energy %and displacement current 
%in the non-relativistic, low-frequency limit with 
$\varepsilon_0 \partial_t \mathbf{E} \ll \mathbf{J}$, which is easily satisfied in magnetospheric events, one can write an equation for the evolution of the magnetic energy
%, and using $\nabla\cdot\mathbf{B}=0$, Poynting's theorem can be rewritten as
%Under the guiding center approximation for $B \neq 0$, we can rewrite $\mathbf{E} = E_{\parallel} \hat{\mathbf{b}} - \mathbf{u}_E \times \mathbf{B}$ and substitute into Eq.~\eqref{eq:em_energy_total}, giving
\begin{equation}
    \frac{\partial}{\partial t}
    \left(
    \frac{B^2}{2\mu_0}
    \right)
    +
    \nabla\cdot
    \left(
    \frac{B^2}{2\mu_0}\vE
    \right)
    =
    W_{\parallel}
    +
    W_{\rm{c}}
    +
    W_{\rm{t}},
    \label{eq:mag_energy}
\end{equation}
where the final three terms are
% not sure use Q or W
\begin{equation*}
    W_{\parallel}
    =
    -J_{\parallel}E_{\parallel},
    \quad
    W_{\rm{c}}
    =
    -\frac{B^2}{2\mu_0}\nabla\cdot\vE,
    \quad
    W_{\rm{t}}
    =
    -\frac{B^2}{\mu_0}\vE\cdot\kappaVec,
\end{equation*}
with $\vE=\bm{E}\times\bm{B}/B^2$ and $\kappaVec=\bdotgradb$, the magnetic curvature.
The three terms on the right side of Eq.~\eqref{eq:mag_energy} correspond to energy changes due to parallel electric-field work, compression, and magnetic tension. 
The dissipation and tension terms have direct linkages to the corresponding expressions for particle energy gain in the guiding-center limit. We emphasize, however, that the energy release terms on the right side of Eq.~\eqref{eq:mag_energy} are valid even when the guiding-center description of particle motion is not valid.

The simulation results on particle energy gain motivate a direct observational test of magnetic energy conversion during reconnection in the magnetotail to determine the relative roles of field-line contraction, magnetic field compression, and parallel electric fields in driving magnetic energy release. 
Multi-point measurements from the four Magnetospheric Multiscale (\textit{MMS}) mission spacecraft, arranged in a nearly regular tetrahedral configuration, allow spatial gradients to be estimated \citep{chanteur1998spatial}.
%Observations from the Magnetospheric Multiscale (\textit{MMS}) mission provide multipoint gradients and high-cadence plasma measurements for studying kinetic-scale energy conversion. 
We use these measurements to test whether the positive flow--curvature alignment expected for contracting magnetic field lines is a signature of reconnection or a more general feature of turbulent plasma.
We compare four magnetotail reconnection intervals \citep{jin2026does} with four magnetosheath turbulence intervals %selected independently of any large-scale reconnection exhaust
%selected without any identification of large-scale reconnection exhaust
\citep{wang2021statistical}.
The magnetosheath intervals are not assumed to be reconnection-free, since turbulent current sheets do contain electron-only reconnection sites \citep{stawarz2022turbulence}. 
Rather, they provide a reference for determining whether a net contraction signature arises generically in kinetic-scale turbulence.
For each interval, we evaluate $\vE\cdot\kappaVec$, $\vi\cdot\kappaVec$, and $\ve\cdot\kappaVec$ to determine whether the ion and electron bulk flows ($\vi$ and $\ve$ are the ion and electron velocities, respectively) share the curvature-aligned sign preference of the $E\times B$ contraction diagnostic. We also
evaluate the parallel, compressional, and magnetic-tension terms in the local magnetic-energy equation (Eq.~\eqref{eq:mag_energy}). 
% should be Eq.(2) instead of Eq.(1) ?
%All four magnetotail intervals show a coherent positive flow-curvature tendency with all three velocities, whereas the magnetosheath intervals show no systematic interval-scale sign preference. 

All four magnetotail intervals exhibit positive skewness in the three flow--curvature diagnostics, while three also have positive medians.
The magnetosheath intervals show no coherent sign preference across events and diagnostics.
This contrast suggests that coherent flow--curvature alignment is a characteristic of magnetotail reconnection but is not a generic characteristic of kinetic-scale turbulence.
%The corresponding magnetic-tension terms tend toward local magnetic-energy release, providing an energetic counterpart to the observed contraction signature.
The details of the \textit{MMS} data analysis are discussed in Section~\ref{sec:data}. 
The results from the observation are presented in Section \ref{sec:results}.
Section \ref{sec:pic_result} provides a comparison with a PIC reconnection simulation.
Section~\ref{sec:concl} summarizes our findings and discusses their relation to previous work.

% reconnection, heating mechanism for nonthermal particle acceleration in different environment
% introduce Fermi term
% previous studies 
% what to do in this study

\section{Data and Diagnostics}\label{sec:data}

We analyze four magnetotail reconnection intervals and four magnetosheath turbulence intervals using Level-2 burst-mode measurements from the \textit{MMS} mission, as listed in Table~\ref{tab:flow_curvature_statistics}.
Magnetic fields are obtained from the Fluxgate Magnetometers (FGM) \citep{russell2016magnetospheric}, ion and electron moments from the Dual Ion Spectrometers (DIS) and Dual Electron Spectrometers (DES), respectively, of the Fast Plasma Investigation (FPI) \citep{pollock2016fast}, and electric fields from the Electric Double Probes (EDP) \citep{torbert2016fields,lindqvist2016spin,ergun2016axial}.
The DIS and DES moments have cadences of 150 and 30~ms, respectively, while FGM samples at 128~Hz.
The selected intervals have continuous burst-mode coverage and a suitable four-spacecraft tetrahedral configuration, which has limited elongation and flattening, reducing the geometric amplification of measurement errors in spatial-gradient estimates.
Unless otherwise stated, vector quantities are expressed in geocentric solar ecliptic (GSE) coordinates.

For each target cadence, the required four-spacecraft measurements and positions are resampled to the corresponding \textit{MMS}1 time base.
Assuming linear spatial variation across the tetrahedron, spatial gradients at its barycenter are reconstructed using the four-spacecraft linear-gradient technique \citep{dunlop2002four}.
For spacecraft $s$, we define the magnetic-field unit vector $\bm{b}_s=\bm{B}_s/|\bm{B}_s|$ and compute $\nabla\bm{b}$ from the four values of $\bm{b}_s$.
The barycenter field direction is $\hat{\bm{b}}=\overline{\bm{B}}/|\overline{\bm{B}}|$, where the overbar denotes the four-spacecraft mean, and the magnetic-field curvature is $\kappaVec=(\hat{\bm{b}}\cdot\nabla)\hat{\bm{b}}$.

After resampling, the electric field and ion bulk velocity are averaged over all four spacecraft, whereas the electron bulk velocity is averaged over spacecraft with valid DES measurements; the averaging and screening procedures are described in detail in the Appendix.
The barycenter $E \times B$ velocity is estimated as $\vE=\overline{\bm{E}}\times\overline{\bm{B}}/|\overline{\bm{B}}|^2$.
For each event, the flow-curvature diagnostics $\vE\cdot\kappaVec$, $\vi\cdot\kappaVec$, and $\ve\cdot\kappaVec$ are evaluated on the \textit{MMS}1 FGM, DIS, and DES time bases, respectively.
Since $\kappaVec$ points toward the local center of curvature, $\vE\cdot\kappaVec>0$ indicates $E \times B$ motion toward that center and is used as a local field-line-contraction diagnostic.
The latter two products test whether the ion and electron bulk flows share the curvature-aligned sign preference of the $E \times B$ flow. %with $B=|\overline{\bm{B}}|$.

The current density is estimated from the four-spacecraft magnetic field measurements using $\bm{J}=(\nabla\times\bm{B})/\mu_0$.
The parallel components are defined as
$J_{\parallel}=\bm{J}\cdot\hat{\bm{b}}$ and
$E_{\parallel}=\overline{\bm{E}}\cdot\hat{\bm{b}}$.
The three terms on the right-hand side of Eq.~\eqref{eq:mag_energy} describe magnetic-energy conversion associated with the parallel electric field, compression or expansion of the $E \times B$ flow, and magnetic tension force, respectively. 
The sign convention means that a negative term on the right-hand side denotes a local sink of magnetic energy through that channel.  % after transport by the magnetic-energy flux. 
In particular, $\vE\cdot\kappaVec>0$ gives $W_{\rm{t}}<0$, relating field-line contraction to local magnetic-energy release through tension.

We exclude samples for which the magnetic field is too small or the field-line curvature is poorly resolved. 
Specifically, we require $|\bm{B}_s|\geq0.5~\mathrm{nT}$ at each spacecraft, $|\overline{\bm{B}}|\geq0.5~\mathrm{nT}$, and the radius of curvature $R_c=|\kappaVec|^{-1}\geq10~\mathrm{km}$.
The $10~\mathrm{km}$ threshold is adopted as a practical lower cutoff motivated by the \textit{MMS} inter-spacecraft separations of order tens of kilometers, since curvature estimates at substantially smaller scales cannot be reliably resolved by the four-spacecraft gradient method.
%The divergence $\nabla\cdot\vE$ is reconstructed from the four spacecraft values $\vE_s=\bm{E}_s\times\bm{B}_s/|\bm{B}_s|^2$ after excluding small $B$ samples.
Electron moments are additionally screened for low density, extreme velocity, and multi-spacecraft inconsistency, as described in the Appendix.

%All statistics are calculated independently for each event.
In Table~\ref{tab:flow_curvature_statistics}, the reported statistics are calculated using only the data from that interval. 
%For each flow-curvature diagnostic $x$, we calculate the standard deviation $\sigma_{\rm all}$ using all valid samples and define the positive fraction as $f_+=N(x>0)/N$, where $N$ is the number of valid samples. 
For each flow-curvature diagnostic $x$, we calculate the standard deviation $\sigma_{\rm{all}}$ using all valid samples.
We then retain samples satisfying $|x|\leq3\sigma_{\rm all}$ and define the positive fraction as $f_+=N_+/N$, where $N$ is the number of retained samples and $N_+$ is the number of those samples with $x>0$.
The skewness of the retained distribution is defined as
\begin{equation}
    \gamma_1(x)
    =
    \frac{\mathbb{E}\!\left[(x-\mu)^3\right]}
         {\left\{\mathbb{E}\!\left[(x-\mu)^2\right]\right\}^{3/2}},
    \label{eq:skewness}
\end{equation}
where $\mu=\mathbb{E}[x]$ and all expectations are taken over the normalized distribution of samples satisfying $|x|\leq3\sigma_{\mathrm{all}}$.
The standard deviation of these retained samples is denoted by $\mathrm{std}$ in the figures and by $\mathrm{std}_{3\sigma}$ in the table.
%where $\mu=\mathbb{E}[x]$ and $\sigma=\sqrt{ \mathbb{E}[(x-\mu)^2]}$ are the mean and standard deviation of the distribution considered.
For the finite retained sample, skewness is evaluated using the third central moment normalized by the cube of the sample standard deviation with denominator $N-1$; the reported $\mathrm{std}$ uses denominator $N$.
Positive (negative) skewness reflects a stronger contribution from positive (negative) deviations from the mean to the third central moment.
The representative time series and probability density functions (PDFs) have axes ranges of $-3\sigma_{\rm all}\leq x\leq3\sigma_{\rm all}$, and samples outside it are omitted from the corresponding flow-curvature time series.
% calc for skewness: std(x,0). display range: std(x,1)
Statistical values listed in the flow--curvature PDF figures and the cross-event values in Table~\ref{tab:flow_curvature_statistics} are evaluated from samples within $\pm3\sigma_{\rm all}$ to reduce the influence of rare extreme values.
%Statistics listed in the representative PDF figures are evaluated from all valid samples, whereas the cross-event values in the summary tables are evaluated from samples within $\pm3\sigma_{\rm all}$ to reduce the influence of rare extreme values.

For each magnetotail interval, we also characterize the magnetic fluctuation amplitude using $\delta B/B$ 
calculated from the \textit{MMS}1 magnetic field. (Here $\delta B/B = \langle|\bm{B}-\langle\bm{B}\rangle|^2\rangle^{1/2} /|\langle\bm{B}\rangle|$, where $\langle\cdot\rangle$ denotes a temporal average over all valid magnetic-field samples within the corresponding interval.)
% try not to relate db/B directly to level of turbulence here
%Its definition and the corresponding $\delta B/ B$ sensitivity check are given in the Appendix. 
The sensitivity of this measure to a small mean magnetic-field magnitude is examined in the Appendix.
%All reported distributions are time-sampled statistics along the \textit{MMS} trajectory. 
We therefore interpret the energy terms in Eq.~\eqref{eq:mag_energy} as local diagnostics and do not attempt to close the volume-integrated magnetic-energy equation along the 1D trajectories of \textit{MMS}.

\section{Observational Results}\label{sec:results}

\begin{figure*}[!tp]
    \centering
    \begin{minipage}[t]{0.72\textwidth}
        \centering
        \includegraphics[width=\linewidth]
        {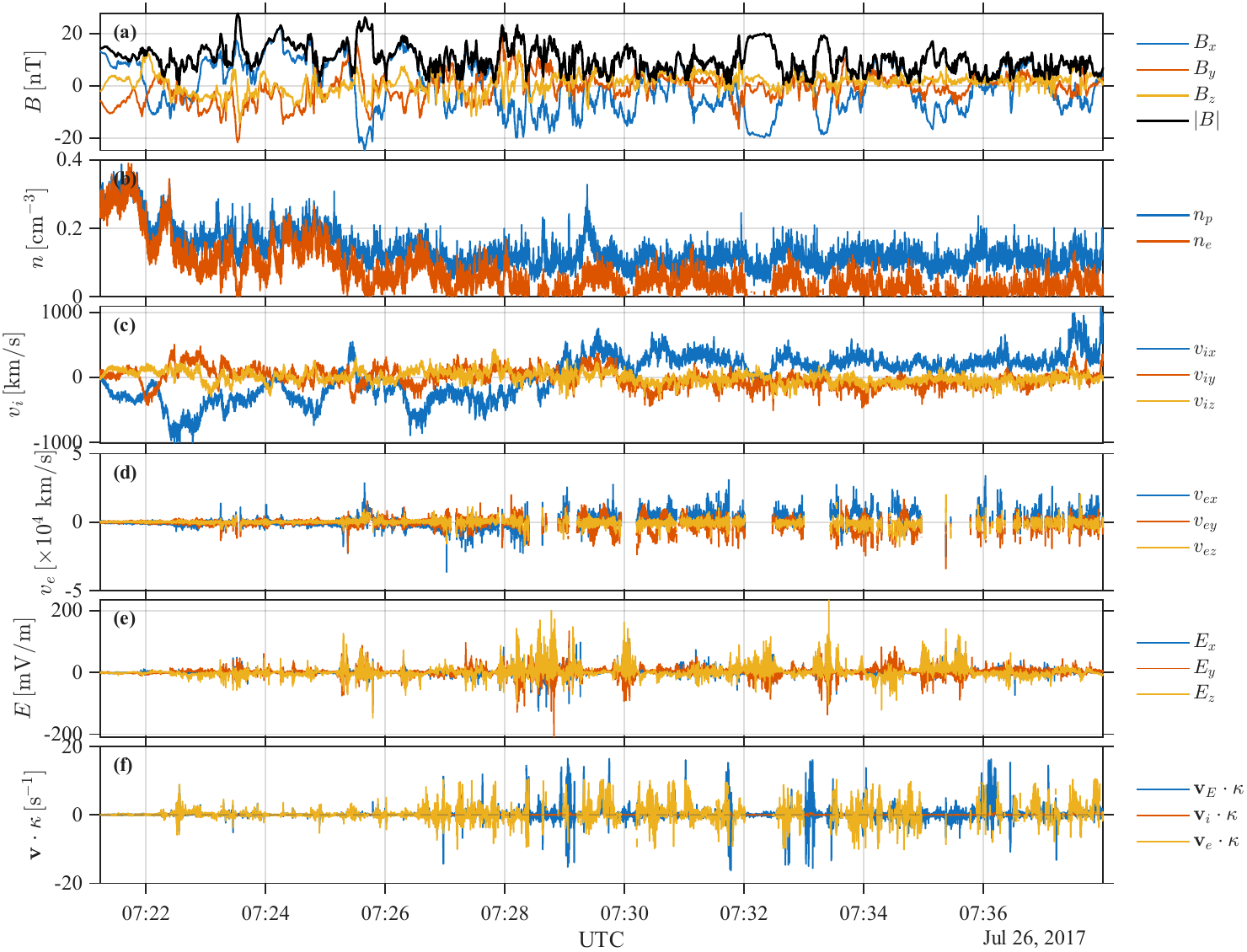}
    \end{minipage}
    \\
    \begin{minipage}[t]{0.72\textwidth}
        \centering
        \includegraphics[width=\linewidth]
        {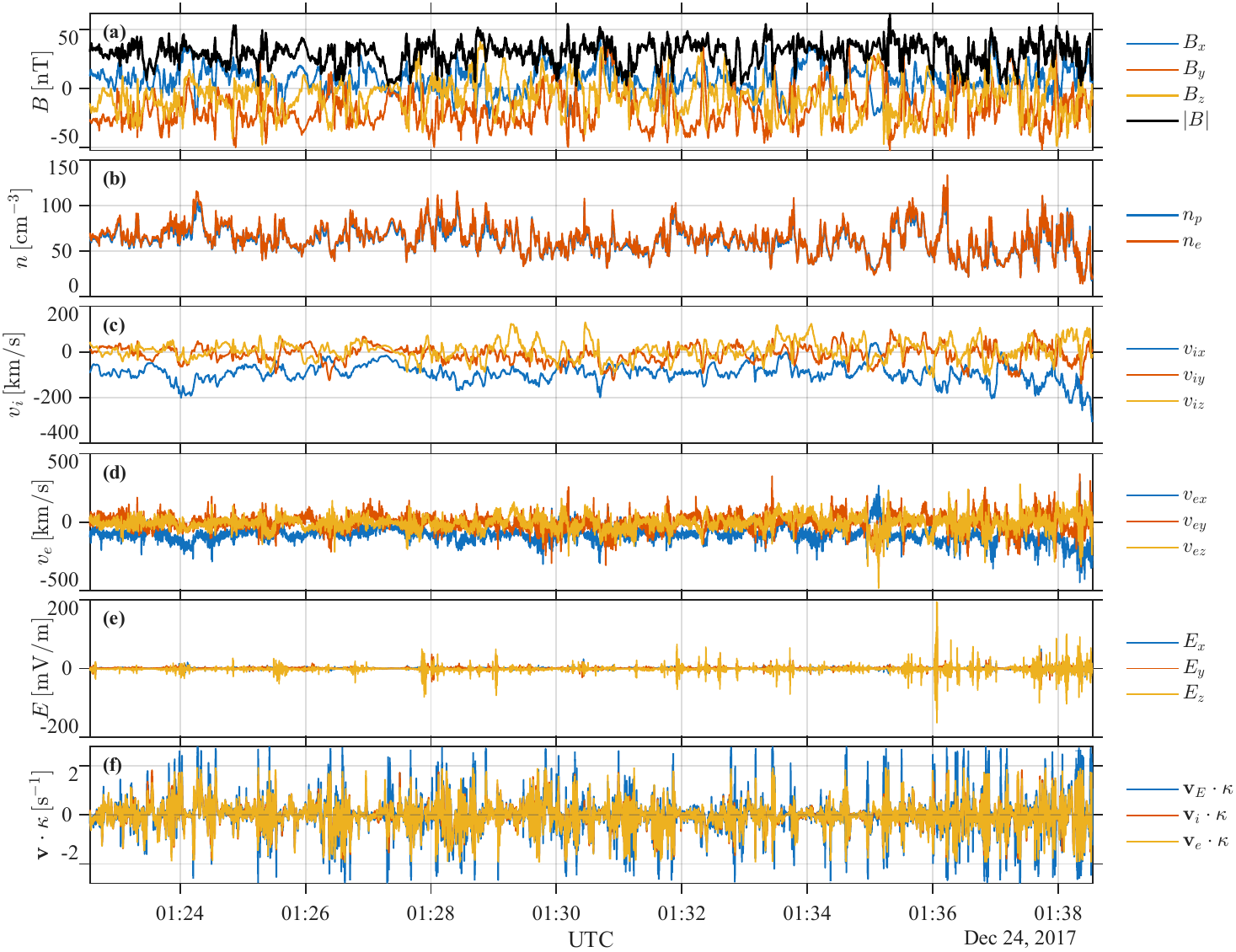}
    \end{minipage}

    \caption{
    Representative burst-mode measurements during the 2017 July 26 turbulent magnetotail reconnection interval (top) and the 2017 December 24 magnetosheath turbulence interval (bottom).
    In each event, the panels show: (a) the three magnetic-field components and $|\bm{B}|$; (b) proton and electron number densities; (c) ion bulk velocity; (d) electron bulk velocity; (e) electric field; and (f) $\vE\cdot\kappaVec$, $\vi\cdot\kappaVec$, and $\ve\cdot\kappaVec$.
    The first five panels contain single-spacecraft measurements from \textit{MMS}1, whereas the flow-curvature quantities in the bottom panel are obtained from the four-spacecraft analysis.
    Each flow-curvature time series in the bottom panels is displayed only within its corresponding $\pm3\sigma_{\rm all}$ range.
    All vector quantities are shown in GSE coordinates.
    }
    \label{fig:timeseries_comparison}
\end{figure*}

Figure~\ref{fig:timeseries_comparison} shows representative measurements from the 2017 July 26 magnetotail reconnection interval (top) \citep{ergun2018magnetic,bergstedt2020statistical} and the 2017 December 24 magnetosheath turbulence interval (bottom) \citep{wang2021statistical}.
Despite their different plasma environments, both intervals exhibit fluctuations in fields and plasma flows, and all three flow--curvature diagnostics contain excursions of both signs, with no persistent common sign evident from the time series alone.
Gaps in the electron velocity result from the DES quality screening described in the Appendix.
We therefore quantify the statistical asymmetry of each flow--curvature diagnostic using distributions constructed separately for each interval.
Table~\ref{tab:flow_curvature_statistics} summarizes the results for all eight intervals.

\startlongtable
\begin{deluxetable*}{lclccccc}
\tabletypesize{\scriptsize}
\tablewidth{0pt}

\tablecaption{
Flow--curvature statistics for four magnetotail reconnection intervals and four magnetosheath turbulence intervals.
For each interval and diagnostic, all listed flow--curvature statistics are evaluated using samples satisfying $|\mathbf{v}\cdot\boldsymbol{\kappa}|\leq3\sigma_{\rm all}$, where $\sigma_{\rm all}$ is the standard deviation calculated from all valid samples before restricting the range.
The positive fraction $f_+$ and the standard deviation $\mathrm{std}_{3\sigma}$ refer to these retained samples.
The median, mean, and $\mathrm{std}_{3\sigma}$ are in units of $\mathrm{s}^{-1}$.
The magnetic fluctuation amplitude $\delta B/B$ is reported only for magnetotail intervals. 
\label{tab:flow_curvature_statistics}
}

\tablehead{
\colhead{Event interval (UTC)} &
\colhead{$\delta B/B$} &
\colhead{Quantity} &
\colhead{$f_+$} &
\colhead{Median} &
\colhead{Mean} &
\colhead{Skewness} &
\colhead{$\mathrm{std}_{3\sigma}$}
}

\startdata
\multicolumn{8}{c}{\textit{Magnetotail reconnection intervals}} \\
\tableline
2017-05-28, 03:57:00--04:01:00
& 3.05 & $\mathbf{v}_{E}\cdot\boldsymbol{\kappa}$
& 0.567 & 0.0131 & 0.0571 & 0.800 & 0.507 \\
{} & {} & $\mathbf{v}_{i}\cdot\boldsymbol{\kappa}$
& 0.563 & 0.00134 & 0.0140 & 5.62 & 0.0728 \\
{} & {} & $\mathbf{v}_{e}\cdot\boldsymbol{\kappa}$
& 0.537 & 0.00589 & 0.0681 & 1.54 & 0.505 \\
\tableline
2017-07-26, 07:21:14--07:38:00
& 8.32 & $\mathbf{v}_{E}\cdot\boldsymbol{\kappa}$
& 0.583 & 0.0364 & 0.257 & 2.79 & 1.52 \\
{} & {} & $\mathbf{v}_{i}\cdot\boldsymbol{\kappa}$
& 0.563 & 0.00498 & 0.0383 & 1.75 & 0.146 \\
{} & {} & $\mathbf{v}_{e}\cdot\boldsymbol{\kappa}$
& 0.606 & 0.0697 & 0.366 & 1.18 & 1.82 \\
\tableline
2017-08-01, 11:20:43--11:30:32
& 2.93 & $\mathbf{v}_{E}\cdot\boldsymbol{\kappa}$
& 0.464 & -0.00269 & -0.00336 & 0.929 & 0.200 \\
{} & {} & $\mathbf{v}_{i}\cdot\boldsymbol{\kappa}$
& 0.454 & -0.00255 & 0.000539 & 0.873 & 0.220 \\
{} & {} & $\mathbf{v}_{e}\cdot\boldsymbol{\kappa}$
& 0.481 & -0.00186 & 0.00732 & 1.09 & 0.285 \\
\tableline
2019-08-31, 11:53:00--12:05:00
& 3.11 & $\mathbf{v}_{E}\cdot\boldsymbol{\kappa}$
& 0.546 & 0.00839 & 0.0615 & 1.77 & 0.575 \\
{} & {} & $\mathbf{v}_{i}\cdot\boldsymbol{\kappa}$
& 0.545 & 0.00136 & 0.0384 & 2.15 & 0.301 \\
{} & {} & $\mathbf{v}_{e}\cdot\boldsymbol{\kappa}$
& 0.539 & 0.00645 & 0.0528 & 1.47 & 0.466 \\
\tableline
\multicolumn{8}{c}{\textit{Magnetosheath turbulence intervals}} \\
\tableline
2016-01-11, 00:57:04--01:00:34
& - & $\mathbf{v}_{E}\cdot\boldsymbol{\kappa}$
& 0.516 & 0.00962 & 0.0347 & 0.00610 & 0.750 \\
{} & {} & $\mathbf{v}_{i}\cdot\boldsymbol{\kappa}$
& 0.483 & -0.0133 & 0.0210 & -0.0623 & 0.813 \\
{} & {} & $\mathbf{v}_{e}\cdot\boldsymbol{\kappa}$
& 0.495 & -0.00418 & 0.0260 & 0.00771 & 0.801 \\
\tableline
2016-12-11, 15:20:14--15:32:34
& - & $\mathbf{v}_{E}\cdot\boldsymbol{\kappa}$
& 0.495 & -0.00505 & -0.0329 & -0.131 & 0.925 \\
{} & {} & $\mathbf{v}_{i}\cdot\boldsymbol{\kappa}$
& 0.500 & 0.0000874 & -0.0172 & -0.0540 & 0.738 \\
{} & {} & $\mathbf{v}_{e}\cdot\boldsymbol{\kappa}$
& 0.495 & -0.00378 & -0.0229 & -0.174 & 0.776 \\
\tableline
2016-12-18, 07:08:34--07:18:14
& - & $\mathbf{v}_{E}\cdot\boldsymbol{\kappa}$
& 0.487 & -0.00504 & 0.0168 & 0.233 & 0.524 \\
{} & {} & $\mathbf{v}_{i}\cdot\boldsymbol{\kappa}$
& 0.495 & -0.00185 & 0.0178 & 0.290 & 0.440 \\
{} & {} & $\mathbf{v}_{e}\cdot\boldsymbol{\kappa}$
& 0.496 & -0.00130 & 0.0176 & 0.241 & 0.472 \\
\tableline
2017-12-24, 01:22:33--01:38:33
& - & $\mathbf{v}_{E}\cdot\boldsymbol{\kappa}$
& 0.473 & -0.0156 & -0.0299 & 0.0553 & 0.559 \\
{} & {} & $\mathbf{v}_{i}\cdot\boldsymbol{\kappa}$
& 0.452 & -0.0304 & -0.0405 & -0.0866 & 0.459 \\
{} & {} & $\mathbf{v}_{e}\cdot\boldsymbol{\kappa}$
& 0.462 & -0.0214 & -0.0390 & -0.125 & 0.462 \\
\enddata
\end{deluxetable*}

\subsection{Flow-Curvature Statistics}
\label{sec:sub_curvature}

Figure~\ref{fig:pdf_comparison} compares the flow-curvature distributions for the representative magnetotail and magnetosheath intervals.
For the 2017 July 26 magnetotail event, the positive fractions calculated using samples within $\pm 3\sigma_{\mathrm{all}}$ are 0.583, 0.563, and 0.606 for $\vE\cdot\kappaVec$, $\vi\cdot\kappaVec$, and $\ve\cdot\kappaVec$, respectively, and the corresponding medians, means, and skewnesses are all positive (Table~\ref{tab:flow_curvature_statistics}).
The three terms therefore exhibit a coherent positive flow-curvature tendency during this interval.

Across the magnetotail sample, the 2017 May 28, 2017 July 26, and 2019 August 31 intervals have $f_+>0.5$ and positive medians, means, and skewnesses for all three diagnostics.
The 2017 August 1 interval instead has $f_+<0.5$ and small negative medians, while retaining positive skewness in all three diagnostics, indicating positive tail enhancement without a positive shift of the distribution centers.
%Thus, three of the four magnetotail intervals show a coherent positive interval-scale tendency.
Thus, three of the four magnetotail intervals reveal a positive flow-curvature trend in all diagnostics. 
For the 2017 August 1 interval, the mean of $\vE\cdot\kappaVec$ is slightly negative despite its positive skewness.
The 2017 July 26 event has the largest $\delta B/B$. The sample of four events is insufficient to infer a quantitative relation between magnetic fluctuation amplitude and flow-curvature asymmetry.
% here I want to show a large dB/B gives a good example to visualize the enhancement of tail in v dot kappa

By contrast, the representative 2017 December 24 magnetosheath interval shows no common positive displacement or skew in the three distributions of flow-curvature.
Across the four magnetosheath reference intervals, $f_+$ ranges from 0.452 to 0.516, while the skewness changes sign among events and velocity diagnostics (Table~\ref{tab:flow_curvature_statistics}).
The magnetosheath samples therefore reveal no coherent positive interval-scale flow-curvature tendency.
Thus, a positive flow-curvature enhancement is common in the selected magnetotail reconnection intervals, while it is not a systematic characteristic of the magnetosheath turbulence reference intervals.

\onecolumngrid
\noindent
\begin{minipage}{\textwidth}
    \centering

    \includegraphics[width=0.98\textwidth]
    {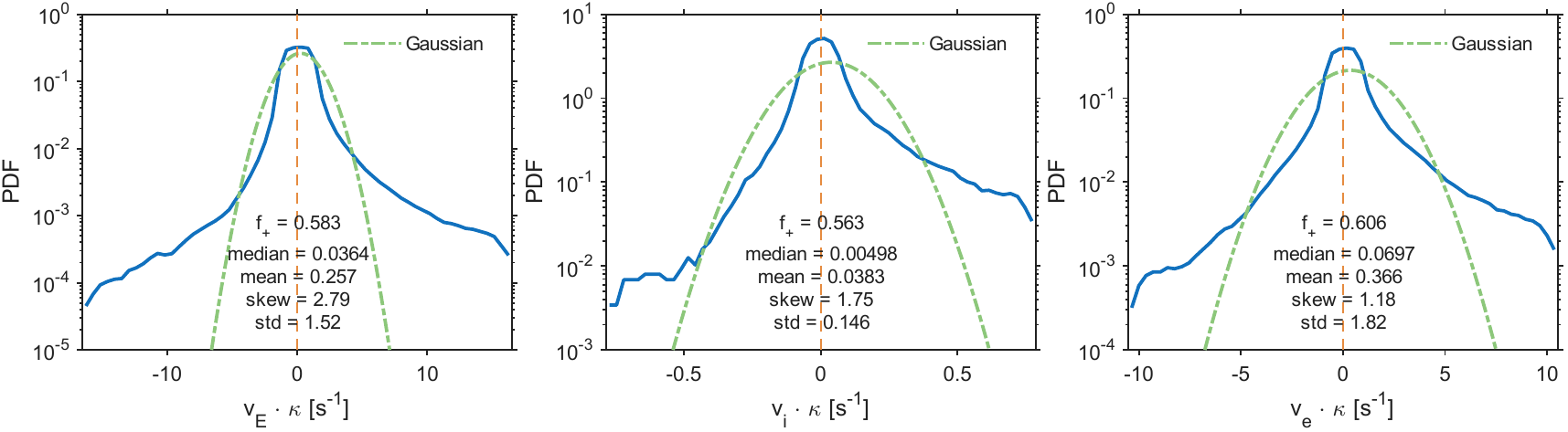}

    \par\vspace{0.5em}

    \includegraphics[width=0.98\textwidth]
    {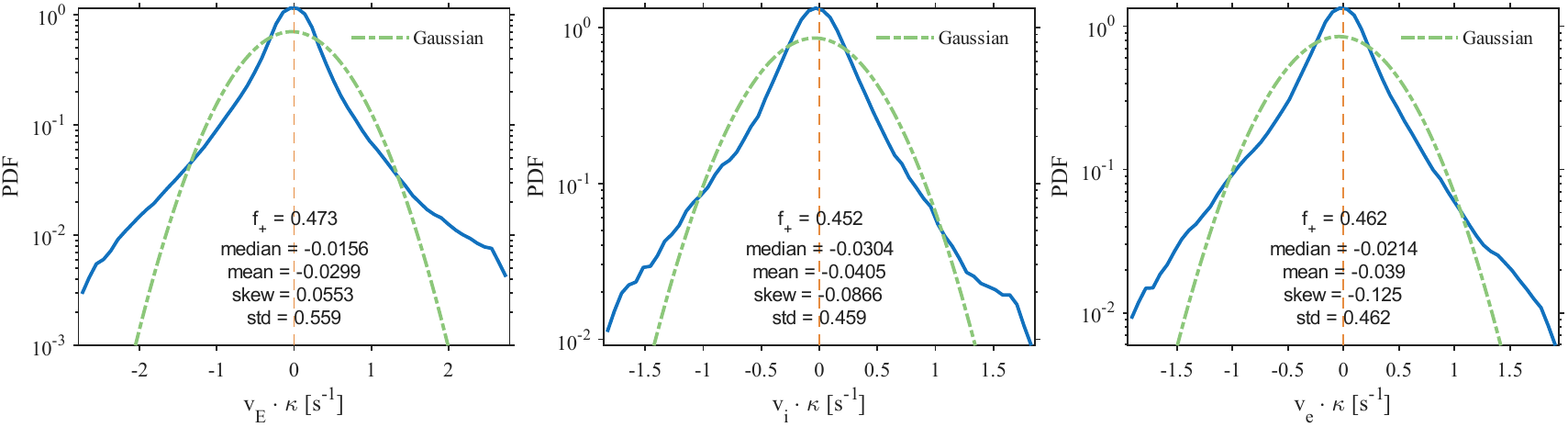}

    \par
    \captionof{figure}{
    Probability density functions (PDFs) of the three flow-curvature diagnostics during the representative 2017 July 26 turbulent magnetotail reconnection interval (upper row) and the 2017 December 24 magnetosheath turbulence interval (lower row).
    In each row, the left, middle, and right panels show $\vE\cdot\kappaVec$, $\vi\cdot\kappaVec$, and $\ve\cdot\kappaVec$, respectively.
    Each horizontal axis is symmetric about zero and spans $\pm3\sigma_{\rm all}$ for the corresponding quantity, and the vertical dashed line denotes zero.
    The annotations give $f_+$, the median, the mean, the skewness, and $\mathrm{std}$ calculated from all retained samples within $\pm3\sigma_{\rm all}$ reported in Table~\ref{tab:flow_curvature_statistics}.
    %The range-matched statistics used for the event comparison, reported in Table~\ref{tab:flow_curvature_statistics}, are instead evaluated using samples within $\pm3\sigma_{\rm all}$ and will be less sensitive to extreme values.% than the range-matched skewness reported in the tables. 
    The green dash-dotted curves show the Gaussian distribution constructed using the mean and standard deviation of the samples within the plotted $\pm3\sigma_{\rm all}$ range in each panel. 
    The PDF densities are normalized using all valid samples. 
    The Gaussian references are scaled so that their integral over the displayed range equals the fraction of valid samples retained within that range.
    }
    \label{fig:pdf_comparison}

\end{minipage}
\par
\twocolumngrid

%Across the twelve event-velocity combinations, $f_+$ ranges from 0.452 to 0.518 and remains close to the symmetric value of 0.5. 
%The skewness takes both positive and negative values, approximately spanning $-0.17$ to $0.22$, and no velocity diagnostic has the same skewness sign in all four intervals. 

\subsection{Magnetic Energy Conversion in the Magnetotail}
\label{sec:sub_mag_energy}

We next examine the three local magnetic-energy conversion terms in Eq.~\eqref{eq:mag_energy}.  Here, negative values denote local magnetic-energy loss, in contrast to Section \ref{sec:sub_curvature} where positive values indicated correlation between $E\times B$ flows and magnetic curvature.

\begin{figure*}[!tp]
    \centering
    \includegraphics[width=0.98\textwidth]
    {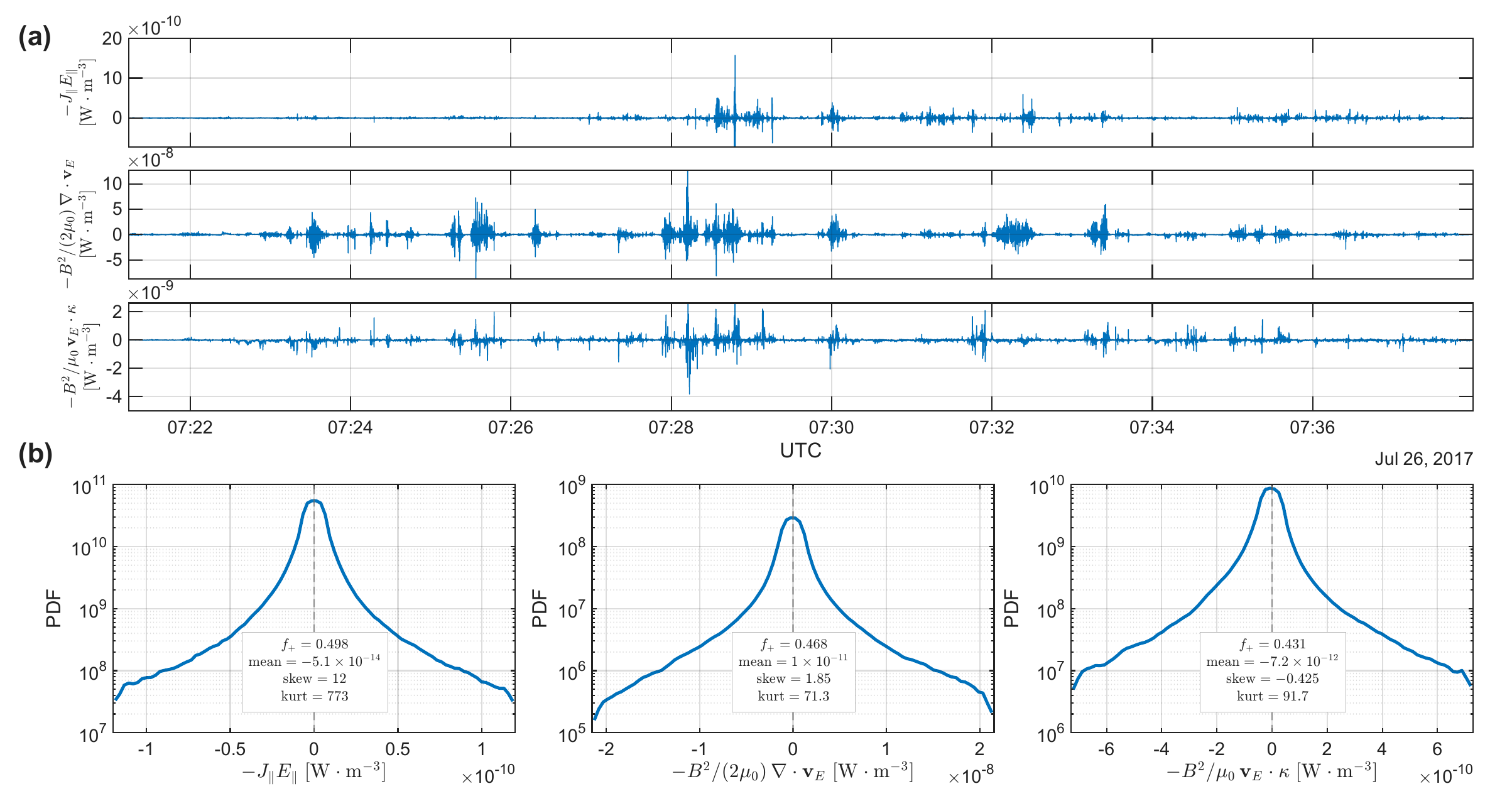}
    \caption{
    Magnetic energy conversion terms for the 2017-07-26 magnetotail reconnection event: 
    (a) time series of three energy conversion terms $-J_{\parallel}E_{\parallel},
    -(B^2/2\mu_0)\nabla\cdot\vE,
    -(B^2/\mu_0)\vE\cdot\kappaVec$, 
    and (b) probability density functions (PDFs) of the three terms.
    The annotated statistics are calculated from all valid samples in the event interval after applying the data-quality criteria.
    }
    \label{fig:mag_energy_terms_ex}
\end{figure*}

Figure~\ref{fig:mag_energy_terms_ex}(a) shows the three terms for the 2017 July 26 magnetotail interval.
All three are intermittent and exhibit short-duration excursions of both signs.
The parallel-field term has smaller fluctuations and fewer large excursions than the compressional and tension terms. The interval-scale sign preferences are not evident from the time series alone.
%In the time series plot, the parallel field term $-J_{\parallel}E_{\parallel}$ is overall small with fewest spikes, while both the compression term $-B^2/(2\mu_0)\nabla\cdot\vE$ and the tension term $-(B^2/\mu_0)\vE\cdot\kappaVec$ exhibit larger excursions.
% but it is confusing to write $-B^2/ \mu_0 \vE\cdot\kappaVec$ 
%However, the net contribution of those terms is not clear from the plot.% with alternatively large positive and negative values.

The corresponding PDFs are shown in Fig.~\ref{fig:mag_energy_terms_ex}(b). 
The parallel-field term is nearly sign-balanced, with $f_+=0.498$ and a mean close to zero, indicating no clear interval-scale preference for magnetic-energy gain or loss through this channel.
%Although strong parallel-field energization may occur locally, it does not produce a net contribution to energy conversion.
Although strong parallel-field energization may occur locally, its net contribution to magnetic-energy conversion is small during this interval.
Consistent with these results, previous analysis of the same event found that the perpendicular field energy conversion dominated over the parallel field energy conversion \citep{bergstedt2020statistical}.
%An analysis of the same reconnection event found significant parallel field--particle energy conversion within plasmoids and current sheets, whereas perpendicular conversion dominated outside these structures. Substantial particle-to-field energy transfer was also observed \citep{bergstedt2020statistical}.
% j para E para is large on structures, but net contribution is small, might move to the discussion part...

The compressional term has $f_+=0.468$ but a positive mean, indicating that its mean is influenced by relatively rare positive excursions.
The tension term shows the clearest negative preference, with $f_+=0.431$ and a negative mean of $-7.20\times10^{-12}\ \mathrm{W \cdot m^{-3}}$. 
This negative tendency is the magnetic-energy counterpart of the positive $\vE\cdot\kappaVec$ tendency identified in Section~\ref{sec:sub_curvature}.

The coexistence of large excursions in both directions of flow-curvature energy conversion with a net negative bias and skew is consistent with recent structure-conditioned statistics of turbulent magnetotail reconnection \citep{wang2026statistical}.
Their species-resolved analysis further identified curvature-drift Fermi energization as the largest net electron energy-deposition mechanism.
%Although those field--particle and electron-energy diagnostics are not identical to the magnetic-energy terms examined here, both analyses distinguish strong bidirectional local exchange from a much smaller net transfer.

Applying the same analysis to all four magnetotail intervals (energy terms are not shown here for the other three intervals), we find that the compressional term often exhibits excursions comparable to or larger than those of the tension term, although its interval-mean sign varies among events.
The tension term, by contrast, consistently exhibits an interval-mean negative sign,
%Thus, in the intervals with a positive $\vE\cdot\kappaVec$ tendency,
demonstrating that magnetic tension produces a preferential channel for the release of magnetic energy.

%This analysis is performed for all four magnetotail events. 
%Among all the intervals, the compression or expansion term is generally comparable or even larger than the tension term.
%Its variation between events may due to local current sheet structures or global compressional effects in the magnetosphere.
%The results establish an energetic correspondence for the representative magnetotail reconnection intervals.

\section{Magnetic Energy Conversion in Antiparallel Reconnection Simulation}
\label{sec:pic_result}

\begin{figure*}[t]
    \centering
    \includegraphics[width=0.98\textwidth]
    {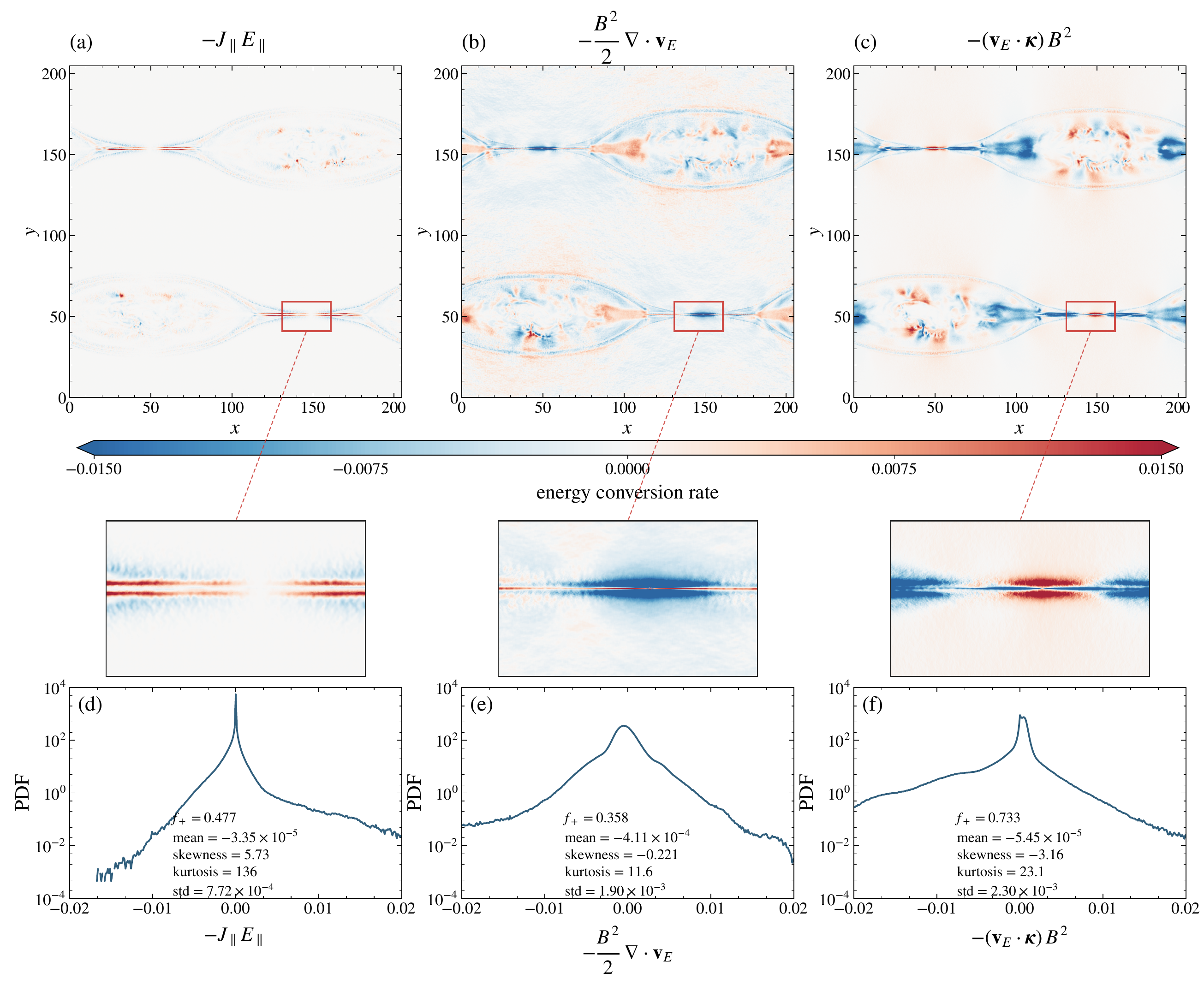}

    \caption{
    Magnetic energy conversion in a 2.5D PIC reconnection simulation.
    Panels (a)--(c) show the spatial distributions of $W_{\parallel}$,
    $W_{\rm c}$, and $W_{\rm t}$ defined in Eq.~\eqref{eq:mag_energy},
    and panels (d)--(f) show their corresponding PDFs.
    The red boxes in panels (a)--(c) indicate the region near the lower X-point, shown at higher magnification in the corresponding insets of panels (d)--(f).
    The PDFs are calculated over the full simulation plane, rather than only the highlighted region.
    Lengths are normalized to the ion inertial length.
    Energy conversion terms in Eq.~\eqref{eq:mag_energy} are evaluated in PIC units.
    Each electric-field component is Gaussian-smoothed with a standard
    deviation of 2.5 grid cells and a truncation radius of 10 grid cells before evaluating the diagnostics.
    PDF densities are normalized over all finite grid cells, whereas
    all annotated statistics use unbinned samples within the displayed
    PDF interval, $[-0.02,0.02]$.
    Kurtosis denotes Pearson kurtosis, with a Gaussian reference value of 3.
    }

    \label{fig:pic_mag_energy}
\end{figure*}

To further investigate the magnetic energy conversion discussed in Section~\ref{sec:sub_mag_energy}, we evaluate the same diagnostics in a 2.5D PIC antiparallel reconnection simulation described by \citet{adhikari2020reconnection}.
The simulation uses the \texttt{p3d} code with a mass ratio of $m_{\mathrm{i}}/m_{\mathrm{e}}=25$, a periodic domain of $204.8d_\mathrm{i} \times 204.8d_\mathrm{i}$, and a grid spacing of $\Delta x=\Delta y = 0.05d_\mathrm{i}$.
Magnetic field and particle number density are normalized to $B_0$ and $n_0$, while length, time, and velocity are normalized to the corresponding ion inertial length $d_\mathrm{i}=c/\omega_{p\mathrm{i}}$, inverse ion cyclotron frequency $\Omega_{c\mathrm{i}}^{-1}$, and Alfv\'en speed $v_{A0}=B_0/\sqrt{\mu_0m_\mathrm{i} n_0}$, respectively.
The flow–curvature asymmetry in spacecraft observations motivates us to explore how contraction, compression, and parallel electric work contribute to magnetic-energy conversion. 
We therefore evaluate these three energy conversion terms, as shown in Fig.~\ref{fig:pic_mag_energy}.
The configuration map reveals how those energy conversion channels behave spatially over the simulation domain.
The statistical values are evaluated over the entire domain, rather than on a 1D trajectory deduced from the spacecraft data.
Note that the magnetic tension term is not specified by $\mathbf v_E\cdot\boldsymbol\kappa$ alone, since it also includes the $B^2$ weighting of the local magnetic energy.

The parallel-field term is weak over most of the domain, with large positive and negative contributions confined to narrow structures in the current sheet near the magnetic x-line. 
The PDF of the compressional term is strongly concentrated near zero and has a large kurtosis of 136, consistent with sparse strong excursions relative to its typical fluctuation level. 
This combination of spatial localization and a narrow central distribution is qualitatively consistent with the intermittent parallel-work signatures and comparatively small fluctuations from the observations.

The compression and magnetic-tension terms exhibit a distinct spatial relationship. 
In the vicinity of the X-points the $\mathbf{v}_E$ flow becomes large just upstream of the x-line due to the large Poynting flux toward the x-line. 
This flow corresponds to $\nabla\cdot\mathbf{v}_E>0$ and causes a local expansion of the magnetic field and a reduction in the magnetic energy. 
In the same upstream region, the plasma flows against the tension thereby locally increasing the magnetic energy.

In the outflow regions, positive compression contributions are produced as the plasma slows on injection into downstream magnetic islands while magnetic tension drives the plasma outflow, releasing magnetic energy. 
% Thus, the outflow contains regions where tension releases magnetic energy while the flow itself is compressed. Those are two opposing contributions to the local balance.
However, we note that the change in the local magnetic energy also depends on the transport term (the divergence term in Eq.~\eqref{eq:mag_energy}).

Compression and expansion also produce magnetic energy increase and decrease throughout a broad region upstream of the current sheet and magnetic island. 
Its PDF has relatively weak skewness and the smallest kurtosis of the three terms. 
%The lower standardized fourth moment is consistent with a less sparse population of substantial fluctuations, although the distribution remains strongly non-Gaussian. 
Overall, the compression term has a negative mean and makes a contribution to converting magnetic energy to flow energy in the system. 

The PDF of the magnetic-tension term has a pronounced negative tail, with a negative skewness.
Within the displayed interval, its mean is slightly negative, although positive values represent 73.3$\%$ of the retained samples. 
Stronger negative contributions therefore outweigh more prevalent positive contributions in the conditional mean. 
This provides a qualitative energetic counterpart to the negative mean tension work in the magnetotail observations and associates strong contraction-related release with extended outflow structures. 
%The PDFs sample locations throughout the two-dimensional plane, but all annotated moments are restricted to the displayed interval; they are not used to establish a complete domain-integrated energy budget.
While the simulation analysis characterizes magnetic energy conversion in 2D, \textit{MMS} observations sample 3D plasma structures along a 1D trajectory. Nevertheless, the 2D simulation results support the overall conclusions deduced from the observational data. %where additional spatial variations may be involved.

\section{Conclusion \& Discussion}\label{sec:concl}

In this study, we use \textit{MMS} measurements to examine the statistics of local magnetic energy conversion during four turbulent magnetotail reconnection intervals and four magnetosheath turbulence intervals. 
All four magnetotail intervals exhibit positive skewness in the distributions of $\vE\cdot\kappaVec$ and the corresponding ion and electron flow--curvature products, whereas the magnetosheath intervals show no coherent sign preference across events and diagnostics.  For comparison, in data with a normal distribution, the standard error of skewness is $\approx \sqrt{6/N}$ where $N$ is the number of data points. For each interval considered here $N\approx 5000$, which implies that a skewness of three times the standard error, or $\approx 0.1$, gives a rough measure of statistical significance.  All four magnetotail intervals greatly exceed this value while only one magnetosheath interval does (and that with skewnesses substantially smaller than any of the magneotail events).

The positive skewness should be interpreted as an enhancement of the positive distribution of the tail values. It is not a systematic positive displacement of the entire distribution of flow-curvature values. 
The common signature across all four magnetotail intervals is therefore an enhanced positive tail of intermittent contraction and curvature-aligned flow excursions.
In three of the four intervals, this tail asymmetry is also accompanied by the fraction of positive events exceeding 50\% and positive median values. 

Previous \textit{MMS} studies have directly identified strong Fermi- or curvature-related electron energization in magnetotail reconnection outflows and ion-scale flux ropes \citep{eriksson2020electron,zhong2020direct}, demonstrating that field-line contraction acts as an important channel for energy conversion in reconnection.
Magnetic curvature alone, however, is not unique to reconnection. 
Numerical and observational studies have shown that turbulence produces intermittent, heavy-tailed curvature distributions, with the largest magnetic curvature preferentially occurring in weak-field regions \citep{yang2019role,bandyopadhyay2020situ}.
PIC simulations further show that turbulent $\vE\cdot\kappaVec$ distributions remain approximately symmetric about zero while broadening and developing heavier tails as $\delta B_0/B_0$ increases \citep{sebastian2025magnetic}.
Our comparison therefore identifies not the width of the distribution or the presence of large-curvature excursions alone, but a coherent positive flow-curvature asymmetry, as measured by the skewness, as the distinguishing statistical property that magnetic reconnection is releasing magnetic energy.
% need to check distribution of v dot kappa in turbulence 
The absence of a comparable interval-scale asymmetry in the magnetosheath intervals indicates that the observed flow-curvature asymmetry is not a generic property of the turbulent intervals, even though localized reconnection may occur within them.
%The absence of a reproducible positive preference of field-line contraction in the magnetosheath intervals indicates that turbulence alone does not generically generate the observed flow-curvature asymmetry in the selected reference sample. 
%Since the two samples differ in global plasma environment as well, the comparison does not isolate turbulence as the sole control parameter.
%Since the magnetotail and magnetosheath represent different plasma environments, this result is most directly interpreted as a characteristic of magnetotail reconnection with a weak guide field, consistent with the higher efficiency of Fermi-type energization in weak-guide-field reconnection in PIC simulations \citep{dahlin2016parallel}.
The magnetotail result is nevertheless consistent with PIC simulations showing more efficient Fermi-type energization in weak-guide-field reconnection \citep{dahlin2016parallel} with a positive skew in the flow-curvature relationship \citep{dahlin2017role}.
In general, the pronounced positive skewness of $\mathbf{v}_E \cdot \boldsymbol{\kappa}$ is a unique signature that can be used to distinguish intervals of plasma turbulence in which reconnection is driving the net release of magnetic energy versus intervals in which reconnection is playing a secondary role in energy exchange. 

We also examine the parallel electric field, compressional, and magnetic-tension terms in the local magnetic-energy equation.
Across all four magnetotail intervals, the parallel electric field term generally exhibits smaller fluctuations than the compressional and tension terms, which is broadly consistent with previous \textit{MMS} observations of Fermi-dominated electron energization in a magnetotail reconnection outflow and predominantly perpendicular turbulent energy conversion \citep{ergun2018magnetic,eriksson2020electron}. 
In contrast, the compressional term can exhibit fluctuations comparable to or larger than those of the tension term. The event-averaged compression term, however, had a variable sign in the four magnetotail events. 
In contrast, the event average of the magnetic tension term is consistently negative and therefore on average released magnetic energy. 
Thus, although the magnetic tension term provides the magnetic-energy counterpart of the contraction signature identified by $\vE\cdot\kappaVec$, tension-mediated contraction is not the only important magnetic-energy conversion channel. 
%Strong compressive exchange is physically plausible near reconnection jet fronts, where pressure buildup can decelerate and divert the outflow and produce substantial compression and energization of the bulk flow \citep{drake20143}. 
%The large event-to-event variation may reflect differences in the local current-sheet and flux-rope geometries, which are known to range from flattened, quasi-one-dimensional structures to more developed quasi-two-dimensional flux ropes \citep{sun2019mms}, or may also contain contributions from larger scale magnetospheric compression or expansion driven by changes in the solar wind dynamic pressure \citep{sibeck1991solar}. 
%These possibilities remain hypotheses, because we cannot separate local reconnection structures from externally driven, large-scale motions.
A caveat is that the event-to-event variability may reflect differences in local reconnection geometry or differences in the spacecraft trajectory with respect to reconnecting current layers. 
%or contributions from larger-scale compression and expansion which the present measurements cannot untangle.

The simulation analysis clarifies the competition between these contributions. 
Expansion just upstream (inflow region) of the X-point contributes negatively as field lines separate and release magnetic energy. In the same upstream region flow opposes the tension, increasing the magnetic energy.  
Tension drives the strong outflow, releasing magnetic energy while the pileup of the outflow as it pushes against the downstream magnetic islands causes the magnetic field to compress, increasing the magnetic energy.
Contraction-related magnetic energy release can therefore coexist with compressive magnetic-energy amplification. 
The spatial distribution plots expose this relationship, while the PDFs show how strong negative tension contributions can outweigh more prevalent positive contributions within the displayed 2D simulation. 
Together with the localized parallel-work structures, these results demonstrate how the three terms exhibit different spatial and statistical signatures, and show the relative role of parallel field, field-line contraction, and compression in magnetic energy conversion.

In summary, our results support the view that the pronounced positive skewness of $\mathbf{v}_E\cdot\boldsymbol{\kappa}$ is a statistical signature that can be used to identify intervals of plasma turbulence in which magnetic reconnection is dominating the release of magnetic energy.  
Its diagnostic value lies in the enhanced positive tail associated with strong field-line contraction, which remains evident despite local fluctuations of both signs.
%These statistical results connect an interval-scale statistical signature when the geometry and energy conversion of a reconnecting system are challenging to diagnose. 
These statistics provide an interval-scale diagnostic when the geometry and energy conversion of a reconnecting system are difficult to determine directly.
Flow–curvature statistics therefore provide a physically motivated diagnostic for identifying reconnection within turbulent plasma and interpreting its role in magnetic-energy conversion.

\section*{Acknowledgments}
Data analysis is performed on the National Energy Research Scientific Computing Center (NERSC). 
MMS data are publicly available from the MMS Science Data Center at the University of Colorado LASP.
We acknowledge NASA grants 80NSSC24K0172 and 80NSSC24K0559.
JFD and MS were supported by NASA grants 80NSSC22K0352 and 80NSSC20K1813. AC acknowledges financial support from the Centre National d’Études Spatiales (CNES), France (ROR: \url{https://ror.org/04h1h0y33}), within the framework of the HelioSwarm and Plasma Observatory space mission.
GC is supported by a postdoctoral fellowship of the Centre National d’Études Spatiales (CNES).

\appendix

\section{Data-Quality and Statistical Robustness}
\label{app:data_quality}

The electron bulk velocity is averaged over the spacecraft with usable moments from the FPI Dual Electron Spectrometers (DES). 
Electron moments from \textit{MMS}4 are unavailable after June 2018, and the electron velocity for the 2019 interval is therefore averaged over \textit{MMS}1--\textit{MMS}3. 
The ion and electron bulk velocities are corrected by subtracting the corresponding FPI spin-tone velocity products before resampling and multi-spacecraft averaging.
At each electron-moment time, a sample is retained only when every spacecraft $s$ included in the average satisfies $n_{\mathrm{e},s}\geq0.01~\mathrm{cm}^{-3}$ and $|\mathbf{v}_{\mathrm{e},s}|\leq5\times10^{4}~\mathrm{km} \cdot \mathrm{s}^{-1}$.
We additionally require $(\max_{s\in\mathcal{S}_e}|\mathbf{v}_{\mathrm{e},s}|) / (\operatorname{median}_{s\in\mathcal{S}_e}|\mathbf{v}_{\mathrm{e},s}|) \leq 5$, where $\mathcal{S}_{\mathrm{e}}$ denotes the spacecraft included in the electron average. 
Samples failing any of these criteria are omitted from $\ve$ and $\ve\cdot\kappaVec$.

For each interval and each flow--curvature diagnostic, $\sigma_{\rm{all}}$ is calculated from all valid samples before applying the amplitude cutoff.
Both the representative PDF annotations and the cross-event statistics in the summary table are calculated from samples satisfying $|x|\leq3\sigma_{\rm{all}}$.
The standard deviation is recalculated from these retained samples and denoted by $\mathrm{std}$ in the figures and $\mathrm{std}_{3\sigma}$ in the table.
We repeated the calculations using all valid samples, 
%the central 99\% of the samples, 
the 99\% of valid samples with the smallest absolute values,
and the $\pm1\sigma_{\rm all}$, $\pm2\sigma_{\rm all}$, and $\pm3\sigma_{\rm all}$ ranges. 
The range-matched skewness converges as the most extreme values are excluded, and the qualitative event-level classification is unchanged over the tested truncated ranges. 
All tests are performed separately for each event; samples from different intervals are not pooled.
For the magnetotail intervals, we also evaluate $\delta B/\langle|\bm B|\rangle$ to assess the sensitivity of $\delta B/B$ to a small value of $|\langle\bm B\rangle|$.
%For the magnetotail intervals, we also evaluate $\delta B/\langle|B|\rangle$ to check the sensitivity of $\delta B/B$ to magnetic field fluctuation with respect to the mean value in the interval.

As a cadence-sensitivity test, we first resample the magnetic field, electric field, spacecraft positions, and electron moments to the \textit{MMS}1 ion-moment cadence, then recompute all three flow-curvature diagnostics. 
%The positive fractions, positive medians, and positive range-matched skewnesses were retained, demonstrating that the observed positive-tail asymmetry is not a result of a high-cadence instrumental effect.
For example, for the 2017 July 26 interval, ion-cadence values (the values in the original cadence are shown in parentheses for comparison) of $f_{+,3\sigma}$ are 0.592 (0.583), 0.563, and 0.629 (0.606), and the corresponding skewnesses are 2.49 (2.79), 1.75, and 3.18 (1.18) for $\vE\cdot\kappaVec$, $\vi\cdot\kappaVec$, and $\ve\cdot\kappaVec$, respectively.
Those values indicate that $f_+>0.5$, positive medians, and positive range-matched skewnesses are retained after resampling to the ion-moment cadence.
This result indicates that the observed positive-tail asymmetry is robust to this change in sampling cadence.

\section{Error Analysis of the Compression Work Term}
\label{app:error_analysis}

\begin{figure*}[t]
    \centering
    \includegraphics[width=0.8\textwidth]
    {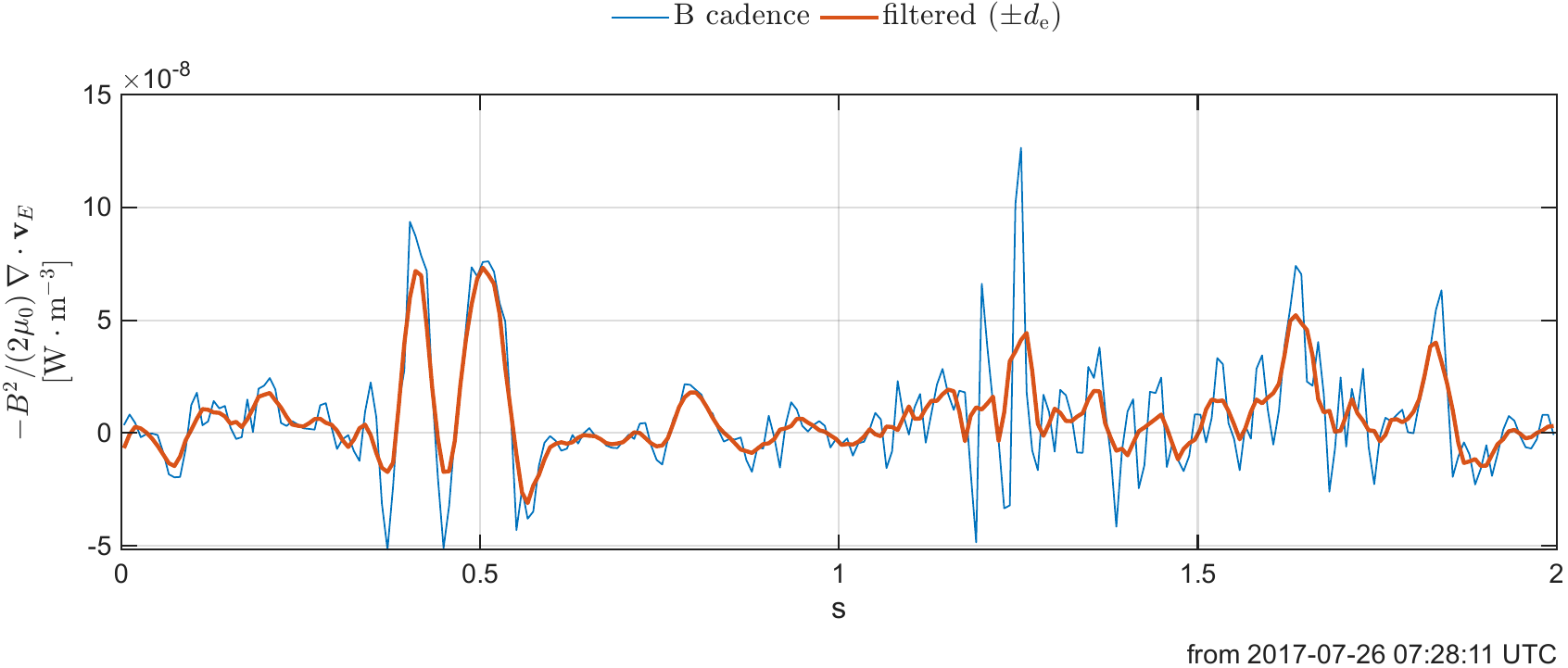}
    \caption{Magnetic compression–expansion term $-B^{2}(2\mu_{0})^{-1}\nabla\cdot\mathbf{v}_{E}$ (original cadence and filtered quantity) during 2017 July 26, 07:28:11–07:28:13 UTC. 
    This is a selected 2~s interval to show the influence of filtering on the raw data.
    The blue curve shows the term evaluated at the magnetic-field cadence, and the orange curve shows a centered boxcar average with a nominal spatial half-width of $d_{\mathrm e}$ under Taylor's hypothesis.
    %The blue curve shows the term evaluated at the magnetic-field cadence, and the orange curve shows a centered boxcar average applied to the same term over a window corresponding to the electron inertial length. 
    }
    \label{fig:test_mag_comp}
\end{figure*}

We also performed an indirect assessment of the possible influence of measurement noise on the magnetic compression term.
%Here we use a 2s interval to test the sensitivity of the magnetic compression statistics to temporal filtering.
We assess the sensitivity to temporal filtering over the full 07:21:14--07:38:00 UTC interval and illustrate its effect in Fig.~\ref{fig:test_mag_comp}, using the 2~s segment from 07:28:11 to 07:28:13 UTC.
In particular, we apply a five-point centered boxcar filter to the term $-B^2\nabla\cdot\mathbf{v}_E/(2\mu_0)$ at the magnetic-field cadence over the full 07:21:14--07:38:00 UTC interval on 2017 July 26.  Within $d_{\mathrm{e}}$ of the central point, when converted to spatial scale by Taylor's hypothesis \citep{taylor1938spectrum}, each filtered value is the arithmetic mean of the central sample, the two immediately preceding samples, and the two immediately
following samples.  As shown in the Figure, the main positive and negative excursions are retained, whereas some narrow peaks are attenuated.

The corresponding statistics are evaluated over the full interval, 07:21:14--07:38:00 UTC.
The fraction of positive samples changes from 46.85$\%$ to 46.75$\%$, and the mean remains approximately $1.03\times10^{-11}\,\mathrm{W \cdot m^{-3}}$.
The skewness changes from 1.85 to 1.96 and the kurtosis from 71.3 to 64.4, indicating that the positive asymmetry and strongly non-Gaussian character persist after filtering.
The root-mean-square amplitude, however, decreases by 26.3$\%$, showing that the fluctuation amplitudes are sensitive to the additional averaging.
Despite the attenuation of narrow peaks, the filtered series retains 73.7$\%$ of the root-mean-square amplitude and 77.2$\%$ of the mean absolute amplitude, together with the principal excursions and distributional asymmetry.
The trend of the magnetic compression term is preserved after filtering, and it supports the robustness of these features to electron-scale filtering.
These results provide supporting evidence for a physically meaningful magnetic compression contribution to energy conversion, rather than a merely rapidly varying measurement noise.
Although this indirect test does not exclude correlated or systematic errors, it strengthens the basis for the physical interpretation of the original B-cadence results presented in the main text.

% -----------------------------------------------------------------------------
% Bibliography
% -----------------------------------------------------------------------------
\bibliographystyle{aasjournal}
\bibliography{arthur_wang}

\end{document}